\documentclass[%
 reprint,
 amsmath,amssymb,
 aps,
]{revtex4-2}

\usepackage{graphicx}% Include figure files
\usepackage{dcolumn}% Align table columns on decimal point
\usepackage{bm}% bold math
\usepackage{siunitx}
\usepackage{fdsymbol}
\usepackage[version=4]{mhchem}
\usepackage{xcolor}
\usepackage[normalem]{ulem}
\newcommand{\cw}[2][]{\if\relax\detokenize{#1}\relax\else{\sout{#1}} \fi{\color{cyan}#2}}
\newcommand{\Dz}{\Delta\zeta}
\graphicspath{{figures/}}

\usepackage{pict2e}

\begin{document}

\preprint{APS/123-QED}

\title{Anomalous electrokinetic bubble mobility in narrow tubes}% Force line breaks with \\

\author{Changwoo Bae}

\author{Anne-Laure Biance}
\email{anne-laure.biance@univ-lyon1.fr}

\author{Menghua Zhao}%

\author{Christophe Ybert}

\affiliation{Universite Lyon 1, CNRS, Institut Lumière Matière, UMR5306, F-69100, Villeurbanne, France}

\date{\today}% It is always \today, today,

\begin{abstract}

The motion of elongated bubbles in narrow channels is classically driven by pressure gradients. Here we uncover an electrically driven mechanism with direct relevance to fuel cells, where gas bubbles accumulating in confined channels under electric fields block active areas and impede performance. We show that an electric field induces bubble electrophoresis in the presence of ionic surfactants, revealing two unexpected behaviors: (i) surfactants qualitatively alter the velocity, both in magnitude and direction, and (ii) confinement enhances it by an order of magnitude, apparently contradicting the increased friction expected from electrokinetic flows. A model coupling hydrodynamic and electrostatic interactions at both the liquid/gas and liquid/channel interfaces rationalizes these findings. Beyond fundamental insights into multiphase electrokinetics, this opens routes to actively evacuate bubbles in fuel cells and other confined electrochemical devices, with applications in reconfigurable nanofluidic devices and multiphase flow in porous media.

%\begin{description}
%\end{description}
\end{abstract}

\maketitle

%\tableofcontents

%\section{\label{sec:level1}First-level heading:\protect\\ The line
%break was forced \lowercase{via} \textbackslash\textbackslash}

The dynamics of multiphase flows in confined geometries govern the efficiency of a vast array of natural and industrial systems. In geological contexts, the transport and trapping of gas bubbles within porous media dictate the success of carbon dioxide sequestration \cite{huppert2014fluid}, hydrocarbon recovery \cite{lee2016activated}, and soil aeration \cite{dutta2015vadose}. More urgently, the manipulation of confined bubbles has emerged as a critical bottleneck in the transition to clean energy technologies. In electrochemical systems—such as polymer-electrolyte membrane fuel cells, advanced aqueous batteries, and hydrogen production units via water splitting—gas bubbles are continuously generated at electrodes in the presence of strong electric fields \cite{zhao2019gas,babich2025oxygen}. When these gas phases become trapped within porous transport layers \cite{vu2012porous}, they block active catalytic sites and drastically increase ohmic resistance, limiting system efficiency.

Traditional strategies to mitigate bubble trapping have focused on the static properties of the porous media such as material roughness, surface wettability, and porosity \cite{he2023strategies}. Dynamically, the addition of surface-active molecules (surfactants) in the liquid phase serves as a primary method to alter interfacial tension, modify three-phase contact lines, and induce solutal Marangoni flows that facilitate bubble detachment \cite{nahidi2020, park2023solutal}. 
Thereafter, the removal of bubbles implies dynamical non-linear processes, which have been thoroughly investigated for pressure induced motion with the so-called ``Taylor bubbles'' in cylindrical
confinement \cite{bretherton1961motion, cantat2013liquid, huerre2015droplets, aussillous2002bubbles, baroud2010dynamics}.

In modern electrochemical systems, bubbles are subjected to complex electrical actuation. While the bulk electrophoresis of bubbles has been explored \cite{bonhomme2017electrokinetic}—demonstrating how added electrolytes screen electrostatic interactions \cite{schnitzer2014electrophoresis, baygents1991electrophoresis} and how surfactants alter interfacial mobility \cite{bonhomme2017electrokinetic}—the behavior of electrically driven bubbles confined within a solid geometry remains under-investigated \cite{takhistov2002electrokinetic}. The effect of the solid is indeed twofold. First, it induces some supplemental electrokinetic (EK) effects that can compete with the ones acting on the bubble. Ionic surfactants in this confined regime then not only modify gas-liquid boundary conditions known to have a key role in EK transport \cite{joly2006liquid, belyaev2011electro, mouterde2018interfacial,joly2014anomalous}, but also actively restructure the electric double layer (EDL) at the gas-liquid interface, modifying fundamentally the magnitude of the EK flows.
Second, confinement modifies bubble shape, as well as flow and electric field profiles inducing complex EK couplings that remain to be understood.

To test the effect of surfactants and probe the interplay between confinement and EKs, we use a model system: a single gas bubble confined in a cylindrical capillary driven by an applied electric field. By measuring the electrophoretic bubble velocity and the generated electrostatic pulling force across varying surfactant concentrations and bubble lengths, we find that surfactant concentration does not simply scale the bubble mobility but can entirely reverse its direction of motion. Thanks to confinement, we show that bubble velocity can be enhanced by one order of magnitude and maximized at an optimal bubble length. These findings offer new insights into the physics of multiphase EK transport and a novel framework for controlling gas transport in electrochemical systems.
In the following, after briefly describing our experimental system, we investigate the effect of surfactants on the electrophoresis velocity, and then examine effects of confinement, non-linearities at high voltage and the non-monotonous dependence on the bubble size.

\begin{figure}
    \centering
    \includegraphics{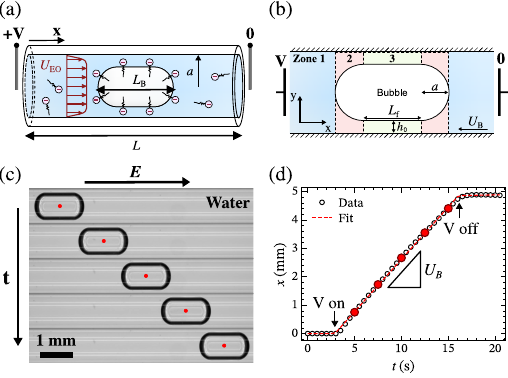}
    \caption{
    (a) Schematic of the setup. A bubble of length $L_B$ is placed in a glass tube of length $L$ and radius $a$, which is filled with a surfactant solution under a voltage difference $\Delta V$. The charged wall drives an electro-osmotic plug flow.
    (b) Zones used in the model.
    (c) Images of a bubble in water under \qty{-300}{V}, taken every \qty{2.5}{s}. The red dots show the center of the bubble.
    (d) Position of the bubble center over time. The voltage is turned on and off at the arrows, and $U_B$ is given by the slope of the dashed line.}
    \label{fig:figure1}
\end{figure}

Our experimental system [Fig.~\ref{fig:figure1}(a)] is made of two reservoirs connected by a glass capillary (length $L=\qty{12.5}{cm}$, inner radius $a=\qty{422}{\um}$), filled with aqueous SDS at concentrations $C_{\text{SDS}}$ ranging from 0.01 to \qty{5}{cmc} ($\text{cmc}=\qty{8.2}{mM}$ \cite{mukerjee1971critical}). An air bubble of length $L_B$, which stays at rest when there is no field, is then put under a dc voltage $\Delta V$, defined as $\Delta V = V(x=L) - V(x=0)$, between \num{-1000} and \qty{1000}{V}. More details on the setup and on the measurements can be found in the Supplemental Material (SM)~\cite{sm}.\nocite{mukerjee1958dilute,muramatsu1976radiotracer,nakagaki1985acid,bergeron1997ttab_1,schulze2006ttab_2,stein2004surface,maleki2011landau,dutta2001analytical,manikantan2020}

When the voltage is switched on, the bubble reaches a constant velocity [Figs.~\ref{fig:figure1}(c) and \ref{fig:figure1}(d)]. Tracking the center of the bubble over time shows that its position increases linearly, and the slope of this curve gives the bubble velocity $U_B$. In deionized water, the bubble simply follows the electro-osmotic flow generated at the wall [Fig.~\ref{fig:figure1}(a)]. This leaves us with two questions: (i) how the ionic surfactants change this motion, and (ii) which role is played by the confinement.

\begin{figure}
   \centering
    \includegraphics{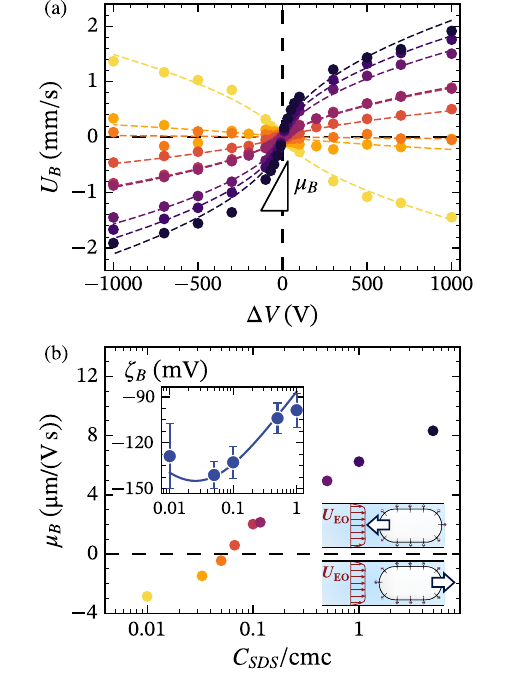}
    \caption{
    (a) Bubble velocity as a function of the applied voltage, for $L_B\simeq\qty{1.35}{mm}$. The colors range from light to dark as the SDS concentration increases: 0.01, 0.033, 0.05, 0.067, 0.1, 0.117, 0.5, 1 and \qty{5}{cmc}. The dashed lines correspond to Eq.~\eqref{eq:UB}, with $\Dz=\zeta_C-\zeta_B$ left as a free parameter.
    (b) Bubble mobility $\mu_B=dU_B/dV$, from the slope of $U_B$ between \num{-100} and \qty{100}{V}, as a function of the SDS concentration. Top inset: sketch of a bubble moving with or against the electro-osmotic flow. Bottom inset: zeta potential of the bubble, $\zeta_B=\zeta_C-\Dz$, with $\zeta_C$ measured separately (see Sec.~S4 in SM~\cite{sm}). The solid line represents Eq.~\eqref{eq:phib} with $\theta=0.048$.}
    \label{fig:figure2}
\end{figure}

To quantify how ionic surfactants alter bubble transport, we first vary the concentration of SDS systematically. {Fig.~\ref{fig:figure2}(a)} shows the resulting bubble velocity $U_B$ as a function of $\Delta V$ for these various SDS concentrations. With respect to the applied voltage, $U_B$ scales linearly at low voltages ({$|\Delta V|$} $\leq \qty{100}{V}$), while it becomes sub-linear for high voltages. More striking is the dependence on SDS concentration: as the surfactant concentration increases, the system undergoes a total motion reversal. To quantify this transition, we extract the bubble mobility $\mu_B = d U_B / d V$ from the low-voltage linear regime [{Fig.~\ref{fig:figure2}(b)}]. The mobility increases with increasing SDS concentration, crossing zero between 0.05 and \qty{0.067}{cmc}, and continues to grow increasingly positive beyond this point. 
Similar reversals are observed for other systems, such as silicone oil droplets of varying viscosities and for air bubbles in TTAB (cationic surfactant) solutions within amine-functionalized glass tubes (SM, \cite{sm}).

{These complex dynamics arise from the competition of a water electroosmotic flow (EO) on the capillary wall and of electrophoresis (EP) of the bubble. First, the ionization of the glass surface in aqueous solution creates an EDL of counter-ions. The electric field exerts a force on these ions, generating an EO flow that drags the bubble in the direction of the electric field $E$. Second, the adsorption of SDS at the gas-liquid interface imparts a surface charge to the bubble, inducing an EP motion, in the direction opposite to $E$, and this effect becomes stronger with increasing surfactant concentration. The observed motion reversal thus marks the point where the EP contribution overcomes the bulk EO flow [{top inset of Fig.~\ref{fig:figure2}(b)}]. As theoretically predicted for colloids in tubes \cite{sherwood2018}, the bubble velocity scales then as $U_B \sim (\zeta_C - \zeta_B)$, with $\zeta_{C,B}$ the zeta-potential of the wall and of the bubble. For a long bubble, one can write (see Sec.~S3 in SM~\cite{sm})
\begin{equation}
U_B \simeq \frac{\varepsilon \Dz}{\eta} \frac{\Delta V}{L_f},
\label{eq:ublin}
\end{equation}
where $\Dz=\zeta_C-\zeta_B$, $\varepsilon$ and $\eta$ are the permittivity and the viscosity of the solution, and $L_f=L_B-2a$ is the length of the flat film [Fig.~\ref{fig:figure1}(b)].

To bridge this competition to the molecular scale, we relate $\zeta_B$ to the surfactant adsorbed on the bubble. The bubble velocity only gives access to $\Dz$, so we have first measured $\zeta_C$ independently by confocal particle tracking (see Sec.~S4 in SM~\cite{sm}), which then gives $\zeta_B$ [bottom inset of Fig.~\ref{fig:figure2}(b)]. The adsorbed density $\Gamma$ is then obtained from surface tension measurements and the Gibbs adsorption equation (see Sec.~S5 in SM~\cite{sm}). Only a fraction $\theta$ of the adsorbed molecules release their counterion \cite{joly2014anomalous,kalinin1996ion}, and the Grahame equation with the surface charge $\theta e\Gamma$ gives \cite{israelachvili2011intermolecular}
\begin{equation}
    \phi_B = \frac{2kT}{e}
    \sinh^{-1}{
    \left(
        \frac{\theta e \Gamma}{\sqrt{8\varepsilon kT N_{A} C_{\text{SDS}}}}
    \right)},
    \label{eq:phib}
\end{equation}
where $k$ is the Boltzmann constant, $T$ the temperature, and $N_A$ Avogadro's number. As discussed below, the adsorbed surfactant makes the interface immobile and $\zeta_B\approx\phi_B$. Equation~\eqref{eq:phib} describes the data with a single parameter, $\theta=0.048$, close to the value 0.076 for TTAB at a free interface \cite{blanc2018electroosmosis}.

Equation~\eqref{eq:ublin} is strictly proportional to $\Delta V$, which cannot explain the sublinearity above \qty{100}{V} [Fig.~\ref{fig:figure2}(a)]. The reason is that Eq.~\eqref{eq:ublin} ignores the liquid in the rest of the tube, which takes up part of the voltage drop and has to be pushed by the bubble. To take the confinement into account, we divide the tube into three zones [Fig.~\ref{fig:figure1}(b)]: the liquid far from the bubble (zone 1, with a total length $L_1=L-L_B$), the two caps (zone 2), and the flat film of thickness $h_0$ (zone 3). Besides the velocity, three quantities are further needed to close the model: the field $E_3$ in the film, the pressure gradient in zone 1 and the film thickness $h_0$.
In each zone, the conservation {equations} of electric current and momentum are written in the frame of the bubble within the lubrication approximation (see Sec.~S3 in SM~\cite{sm}), as well as a relationship for the thickness selection $h_0$.

\textit{Current conservation.} The field $E_3$ depends on the electrical resistances of the three zones, which are placed in series. For convenience, the resistance of each zone $i$ is written as an equivalent length $\ell_i$, that is, the length of a film with cross section $2\pi a h_0$ that would have the same resistance. Zone 1 then corresponds to $\ell_1=2h_0L_1/a$, and the caps to $\ell_2=2\sqrt{2ah_0}\arctan\sqrt{a/2h_0}$ (see Sec.~S3 in SM~\cite{sm}). The field in the film is then given by
\begin{equation}
E_3=\frac{-\Delta V}{L_f+\ell_1+\ell_2}.
\label{eq:E3}
\end{equation}
For a long bubble at low voltage, the film is only a few tens of nanometers thick and $\ell_1,\ell_2\ll L_f$, which gives $E_3\simeq-\Delta V/L_f$, the field used in Eq.~\eqref{eq:ublin}. We omitted here effects of surface conductivity, {which appear} negligible when fitting our experimental data (see Sec.~S3 in SM~\cite{sm}).

\textit{Thickness selection.}
At the surface of the bubble, we consider the interface as immobile (no slip), as it is usually done for Taylor bubbles with surfactants \cite{shen2002fiber,cantat2013liquid}. This choice is also supported by a control experiment with oil drops: a small air bubble trapped inside a drop moves at the same velocity as the drop, which shows that there is no internal flow, and the velocity of the drops does not change when their viscosity is increased 50 times (see Fig.~S6 in SM~\cite{sm}). An immobile interface can still drive the liquid electrically, as the liquid slips outside of the EDL at the EO velocity $-\varepsilon\zeta_B E/\eta$ \cite{blanc2018electroosmosis}. 
The conservation of the flux between the film and the caps, together with the static shape of the caps, leads to the Bretherton law for an immobile interface \cite{shen2002fiber,cantat2013liquid} (see Sec.~S3 in SM~\cite{sm}),
\begin{equation}
h_0 = C' a \left(\frac{\eta |U_B|}{\gamma}\right)^{2/3},\qquad C'\simeq 2.13,
\label{eq:h0}
\end{equation}
where $\gamma$ is the surface tension, and $C'$ is $2^{2/3}$ times the value $C\simeq1.34$ of a stress-free interface. In our experiments, the capillary number $\eta U_B/\gamma$ varies from $10^{-7}$ to $10^{-4}$, within the validity range of the Bretherton law \cite{bretherton1961motion}, and $h_0$ accordingly ranges from about 30 to \qty{1700}{nm}, except close to the reversal points, where the bubble almost stops.

\textit{Momentum conservation.} In the flat film (zone 3), there is no pressure gradient, and in the frame of the bubble the flow is a simple shear between the electro-osmotic velocities at the bubble surface and at the moving wall. The stress that the wall applies on the liquid is then $\tau=\eta(-\varepsilon\Dz E_3/\eta-U_B)/h_0$.  The velocity then follows from a force balance on the liquid around the bubble. Without wall stress, the bubble would move at $-\varepsilon\Dz E_3/\eta$, which is the velocity in Eq.~\eqref{eq:ublin} where $-\Delta V/L_f$ is replaced by $E_3$. A confined bubble, however, has to push the liquid column of length $L_1$ ahead of it, which requires a Poiseuille pressure difference $\Delta P\simeq8\eta L_1U_B/a^2$. As the bubble moves at constant velocity, and the electric force on the surrounding liquid has no axial component (see Sec.~S3 in SM~\cite{sm}), this pressure can only be balanced by the wall stress in the film and around the caps,
\begin{equation}
\pi a^2\Delta P = 2\pi a\int\tau\,\mathrm{d}x .
\label{eq:fb}
\end{equation}
Inside the film, the wall stress is uniform, and Eq.~\eqref{eq:fb} becomes $8\pi\eta L_1U_B=2\pi aL_f\tau$. The velocity is then equal to $-\varepsilon\Dz E_3/\eta$ multiplied by the factor
{$L_f/(L_f+4L_1h_0/a)$, which compares} the friction coefficient of the film, $2\pi a\eta L_f/h_0$, to that of the liquid column, $8\pi\eta L_1$. When the stress around the caps is also included (see Sec.~S3 in SM~\cite{sm}), we obtain
\begin{equation}
\begin{aligned}
&U_B=-\frac{\varepsilon\Dz}{\eta}\,E_3\,\Phi,\\
&{\Phi=\frac{\dfrac{4L_1h_0}{a^2}+\dfrac{L_f}{h_0}+\alpha\sqrt{\dfrac{a}{h_0}}}{\dfrac{4L_1}{a}\left(1-\dfrac{h_0}{a}\right)+\dfrac{L_f}{h_0}+5\alpha\sqrt{\dfrac{a}{h_0}}},}
\end{aligned}
\label{eq:UB}
\end{equation}
where
{$\alpha=\pi/\sqrt{2}$. In both the numerator and the denominator of $\Phi$, the three terms are associated with the liquid column (zone 1), the flat film (zone 3), and the caps (zone 2), respectively.}
For very long bubbles,
{since the film terms $L_f/h_0$ dominate,}
Eq.~\eqref{eq:ublin} is then recovered.
With $\Dz$ as the only free parameter for each concentration, Eq.~\eqref{eq:UB} follows the whole voltage dependence [dashed lines in Fig.~\ref{fig:figure2}(a)]. Sublinearity arises from the sublinear dependence of the electric field $E_3$ on the applied voltage, mediated by its relation to $h_0$: as $\Delta V$ increases, $h_0$ grows, making $E_3$ vary nonlinearly with $\Delta V$.

\begin{figure}
    \centering
    \includegraphics{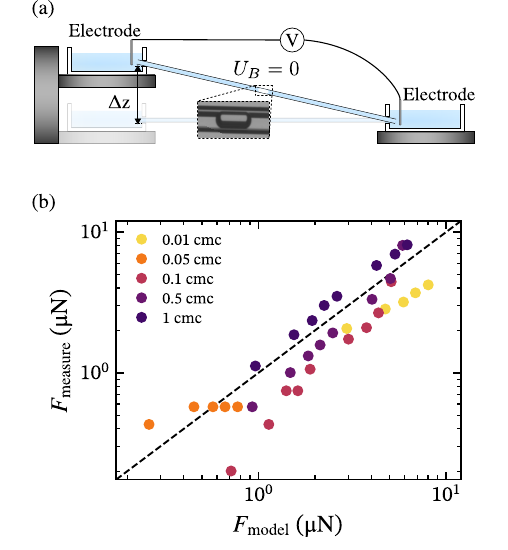}
    \caption{
    Force measurement.
    (a) Schematic of the setup. One of the reservoirs is raised by $\Delta z$ until the hydrostatic pressure stops the bubble ($U_B=0$).
    (b) Measured force as a function of the prediction of Eq.~\eqref{eq:forcegravity}, for five SDS concentrations. The dashed line has a slope of 1, and no parameter has been adjusted.}
    \label{fig:figure4}
\end{figure}

To go further, we evaluate the force exerted on the bubble during the EK transport process. By tilting the capillary vertically, we balance the electrical driving force against gravity [Fig.~\ref{fig:figure4}(a)]. For various applied voltages, we measure the hydrostatic height $\Delta z$ required to immobilize the bubble, yielding a hydrostatic force $F_{\text{measure}} \simeq \rho g \Delta z \pi a^2$. On the analytical part, this hydrostatic force supplements the force induced by the pressure gradient [left-hand side of Eq.~\eqref{eq:fb}] and is balanced by the stress induced on the bubble by the liquid flow.
By introducing the measured value of $U_B$ in the same condition for a horizontal tube, the force plotted in Fig.~3(b) should then read (see Eq.~(S52)
in SM \cite{sm}),
\begin{equation}
F_{\text{model}}=2\pi\eta a U_B \bigg[ \frac{{4L}_1}{a}(1-\frac{{h}_0}{a})+\frac{L_f}{h_0}+5\alpha\sqrt{\frac{a}{h_0}} \bigg].
\label{eq:forcegravity}
\end{equation}

Figure~\ref{fig:figure4}(b) displays the measured force against the model predictions across two orders of magnitude in surfactant concentration. The quantitative agreement obtained confirms the validity of our hydrodynamic model in the confined geometry.

\begin{figure}
    \centering
    \includegraphics{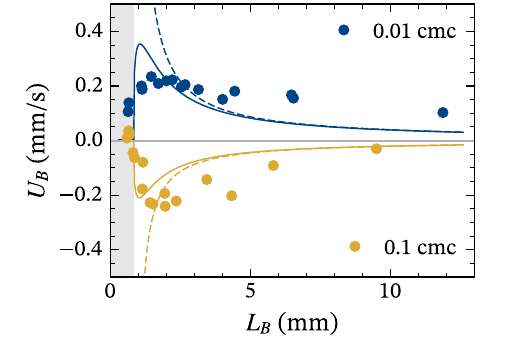}
    \caption{
    Bubble velocity as a function of the bubble length, at $\Delta V=\qty{-100}{V}$, for \qty{0.01}{cmc} and \qty{0.1}{cmc} SDS. The solid lines show the full model [Eq.~\eqref{eq:UB}] and the dashed lines the limit of long bubbles [Eq.~\eqref{eq:ublin}]. The gray area marks the range of spherical bubbles ($L_B<2a$).}
    \label{fig:figure3}
\end{figure}

Other consequences of confinement are apparent when the bubble velocity is plotted as a function of bubble length, as reported in Fig.~\ref{fig:figure3}. The observations fall two limiting cases. A bubble much smaller than the tube leaves the field $-\Delta V/L$ unchanged and moves at $\varepsilon\Dz\Delta V/(\eta L)$ \cite{schnitzer2014electrophoresis}. In contrast, an elongated bubble concentrates the voltage drop in its surrounding film and, according to Eq.~\eqref{eq:ublin}, moves $L/L_f$ times faster, more than one order of magnitude in our experiments. This gain decreases as the film becomes longer, and long bubbles slow down as $1/L_f$ (dashed lines in Fig.~\ref{fig:figure3}).
The bubble velocity passes then through a maximum in between these two limits. To be quantitative, we extend our theoretical approach to predict the bubble velocity as a function of confinement in the spherical regime (see Sec.~S3E in SM~\cite{sm}). The bubble velocity increases with confinement, mainly because the local electrical field is enhanced when the bubble size approaches  the tube diameter. This corresponds to a divergence of the stress in the remaining gap, defining the limit of the spherical regime, which holds as long as the stress is below the capillary stress $\simeq 2\gamma/a$. In the flat film limit, our approach remains valid {provided} that scale separation holds (i.e., the flat film is {longer} than the transition regions, see Sec.~S3C in SM~\cite{sm}). Eq.~\eqref{eq:UB} shows a maximum, arising from the competition between {a longer film weakening} $E_3$ (voltage spread over a larger distance) and {a longer film pushing} the liquid column more easily, {which increases} $U_B$. The model predicts the maximum at $L_B\approx\qty{1.1}{mm}$, slightly below the measured value (1.5 to \qty{2}{mm}), maybe due to a thicker film because of gravitational effects among other factors.

To evaluate the efficiency of this transport, we compare the mechanical power $P_m=FU_B$ with the electrical power $P_e=\Delta V^2/R_{\text{tot}}$. For a bubble with $h_0\ll a$ and $a\ll L,L_f$, the efficiency is $q=P_m/P_e\simeq\rho_e\varepsilon^2\Dz^2/(\eta h_0^2)$, where $\rho_e$ is the resistivity of the solution (see {Sec.~S3D} in SM~\cite{sm}). The bubble acts like a nanochannel of thickness $h_0$, and the transport is most efficient when the film is thin, which is the case for small tubes or when the bubble moves slowly. For electrolytic bubbles trapped in a nanoporous membrane, there is thus a trade-off between fast and efficient removal. Surfactants help here, since (i) they increase the zeta potential of the bubbles and $q\propto\Dz^2$, and (ii) {they} prevent bubble coalescence and {keep} their size in the optimal regime.

In conclusion, we have shown that a confined bubble in an electric field is driven by opposing electrokinetic effects, the electro-osmosis of the wall and the electrophoresis of the bubble. By changing the surfactant concentration, the bubble can be made to follow the electro-osmotic flow, to stop, or to move against it, and the same reversal has been observed for oil drops and with a cationic surfactant. Confinement, however, does more than simply add these two contributions. The bubble creates its own thin film, in which the field is concentrated, but it still has to push the liquid in front of it. This balance makes the velocity sublinear in voltage, leads to an optimal bubble length, and fixes the force needed to stop the bubble. Similar effects can be expected whenever bubbles or drops move through narrow channels under a field, from electrolyzers and fuel cells to lab-on-a-chip devices. Future work should look into collective effects, such as the production and growth of bubbles, or the motion of bubble trains.

The authors thank C. Cottin-Bizonne, O. Bonhomme and F. Vialla for useful discussions. This project was funded by the ANR project Soft Nanoflu (ANR-20-CE09-0025-03).
%\nocite{*}

\appendix

\bibliography{biblio}% Produces the bibliography via BibTeX.

\clearpage
\onecolumngrid
\pagestyle{empty}
% Supplemental Material appended page by page (pdfpages misplaces pages under revtex's output routine)
\newcount\smpage \smpage=1
\pdfximage{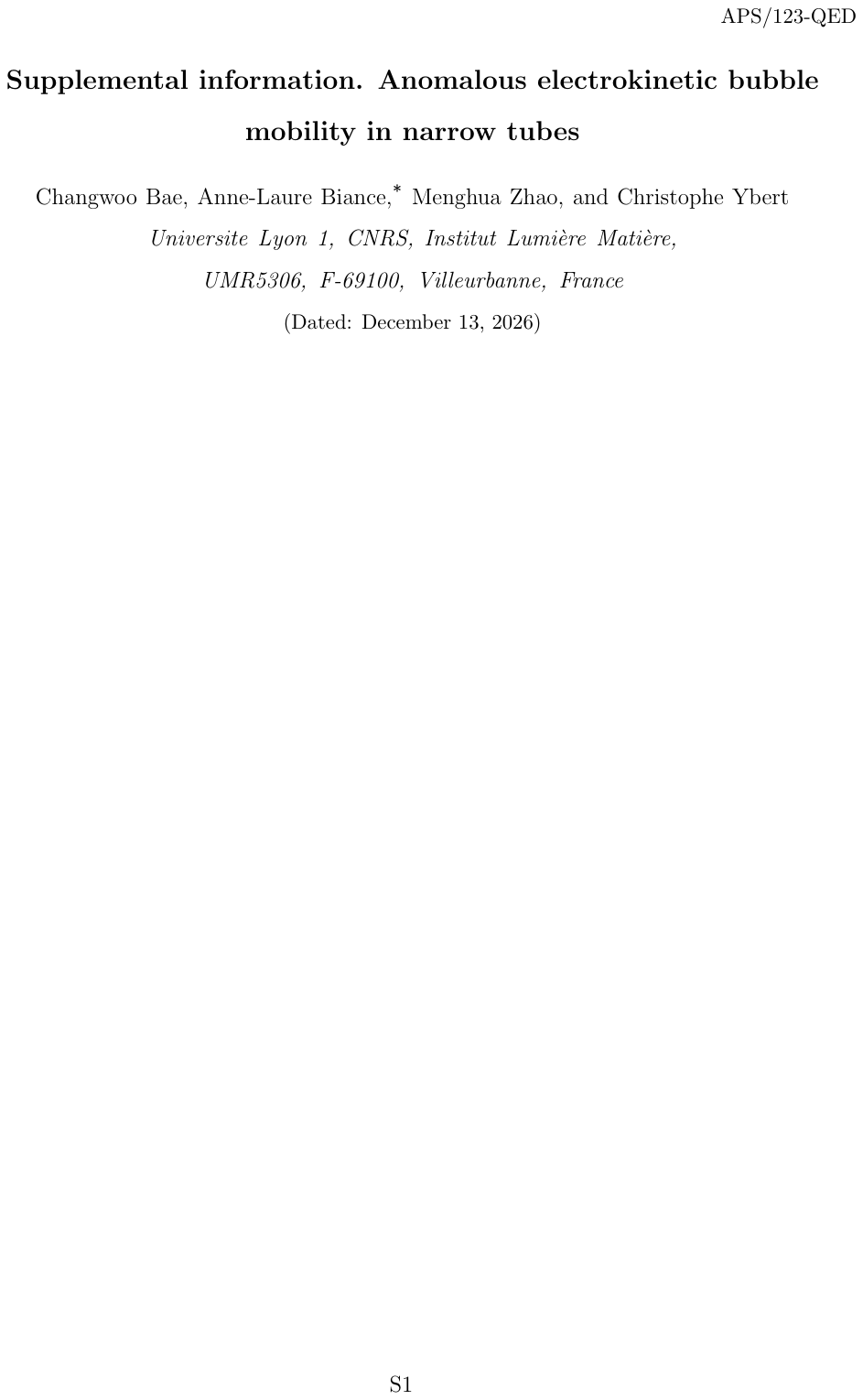}\edef\smpages{\the\pdflastximagepages}
\loop
  \null\vfill
  \begin{picture}(0,0)\put(\dimexpr-1in-\hoffset-\oddsidemargin,\dimexpr-\paperheight+1in+\voffset+\topmargin+\headheight+\headsep+\textheight\relax){\includegraphics[page=\the\smpage,width=\paperwidth,height=\paperheight]{SM.pdf}}\end{picture}
  \clearpage
  \advance\smpage 1
\ifnum\smpage>\smpages\else\repeat

\end{document}